# Supplementary Materials

# Quantum Dots as Electrostatic Nanoprobes for Functional Imaging of the Tumor Microenvironment using Quantum-Confined Stark Effect

*Natalia D. Strekal*[1,*], *Aleksandr A. Knysh*[2,3], *Inna G. Motevich*[1], *Andrey V. Shulga*[4], *Anna O. Orlova*[5], *Sergey A. Maskevich*[1,6,*], *Igor Nabiev*[2,7,*]

[1] Yanka Kupala State University of Grodno, 230023 Grodno, Belarus

[2] Nano-Photon Research Center, National Research Nuclear University MEPhI (Moscow Engineering Physics Institute), 115409 Moscow, Russia

[3] Life Improvement by Future Technologies (LIFT) Center, 121205 Moscow, Russia

[4] Grodno State Medical University, 230009 Grodno, Belarus

[5] International laboratory "Hybrid nanostructures for biomedicine", International Research and Education Centre for Physics of Nanostructures, ITMO University, 191002 St. Petersburg, Russia

[6] Belarusian State University, International Sakharov Environmental Institute BSU, 220070 Minsk, Belarus

[7] Université de Reims Champagne-Ardenne, BioSpecT UR-7504, 51100 Reims, France

* Corresponding authors: nat@grsu.by (N.D.S.); sergei.maskevich@gmail.com (S.A.M.); igor.nabiev@univ-reims.fr (I.N.)

# Supplementary Note 1. Theoretical Basis of the QCSE-Based Stark Analysis Used in This Work.

The Stark effect can arise in chromophores in response to either an externally applied electric field or local electric fields generated by surrounding ions and other charged species. The interaction energy, $\Delta E$, of an electric dipole moment, $\mu$, with an electric field, $F$, is described by **Equation (Eq.) 1**:

$$\Delta E = -\left(\vec{\mu} \cdot \vec{F}\right) \qquad (\textbf{Eq. 1})$$

This interaction is linear with respect to the electric field and corresponds to the linear Stark effect, for which the magnitude of the energy shift is proportional to the field strength.

If the system has no pronounced permanent dipole moment but possesses a finite polarizability, $\alpha$, an electric field induces a dipole moment, as described by **Eq. 2:**

$$\vec{\mu}_{ind} = \alpha \vec{F} \qquad (\textbf{Eq. 2})$$

The interaction energy of the induced dipole with the electric field is then described by **Eq. 3,** demonstrating its quadratic dependence on the electric field strength:

$$\Delta E = -\left(\vec{\mu}_{ind} \cdot \vec{F}\right) = -\alpha F^2 \qquad (\textbf{Eq. 3})$$

Therefore, this phenomenon is referred to as the quadratic Stark effect. A more rigorous expression for the interaction energy can be obtained by accounting for the work performed during field-induced polarization. For an infinitesimal change in the electric field, $dF$, the corresponding differential work, $dA$, is given by **Eq. 4**:

$$\Delta E = -A = \int_0^F \alpha F \cdot dF = -\frac{1}{2} \alpha F^2 \qquad (\textbf{Eq. 4})$$

The scalar relation given in **Eq. 2** applies to isotropic systems, such as the hydrogen atom. For molecules and other anisotropic systems, however, the polarizability $\alpha$ is generally a second-rank tensor whose components are determined by the symmetry and electronic structure of the system.

Quantum dots (QDs) are approximately spherically symmetric nanostructures, and the wavefunctions of their photoexcited charge carriers can be described, within a simplified confinement model, by radial probability distributions for the hole and electron, $R_h$ and $R_e$, respectively. Owing to this approximate spherical symmetry, the polarizability of QDs can, to a first approximation, be treated as an isotropic scalar quantity. In this respect, QDs are often regarded as “artificial atoms,” allowing their response to a weak external electric field to be considered, within a simplified model, by analogy with the Stark effect in the hydrogen atom [1].

In perturbative Stark theory, an electric field can be considered weak when the field-induced energy shifts or splittings remain small compared with the characteristic energy separation between the relevant unperturbed states. In the present study, the largest PL spectral shift observed for CdSe/ZnS QDs in aqueous solutions or fixed intestinal tissue sections was approximately 22 meV, substantially smaller than the characteristic width of the excitonic absorption feature (~200 meV). This comparison supports treatment of the observed field-induced spectral perturbations within the weak-field regime, although the excitonic linewidth should not be regarded as strictly equivalent to the spacing between adjacent quantized energy states.

For the hydrogen atom in a weak electric field, the linear Stark effect produces a symmetric splitting of the relevant degenerate energy levels (Figure S1a, left). By contrast, the quadratic Stark effect produces a second-order energy shift proportional to $\boldsymbol{F^2}$; for the ground state of hydrogen, this corresponds to a lowering of the energy (Figure S1a, right).

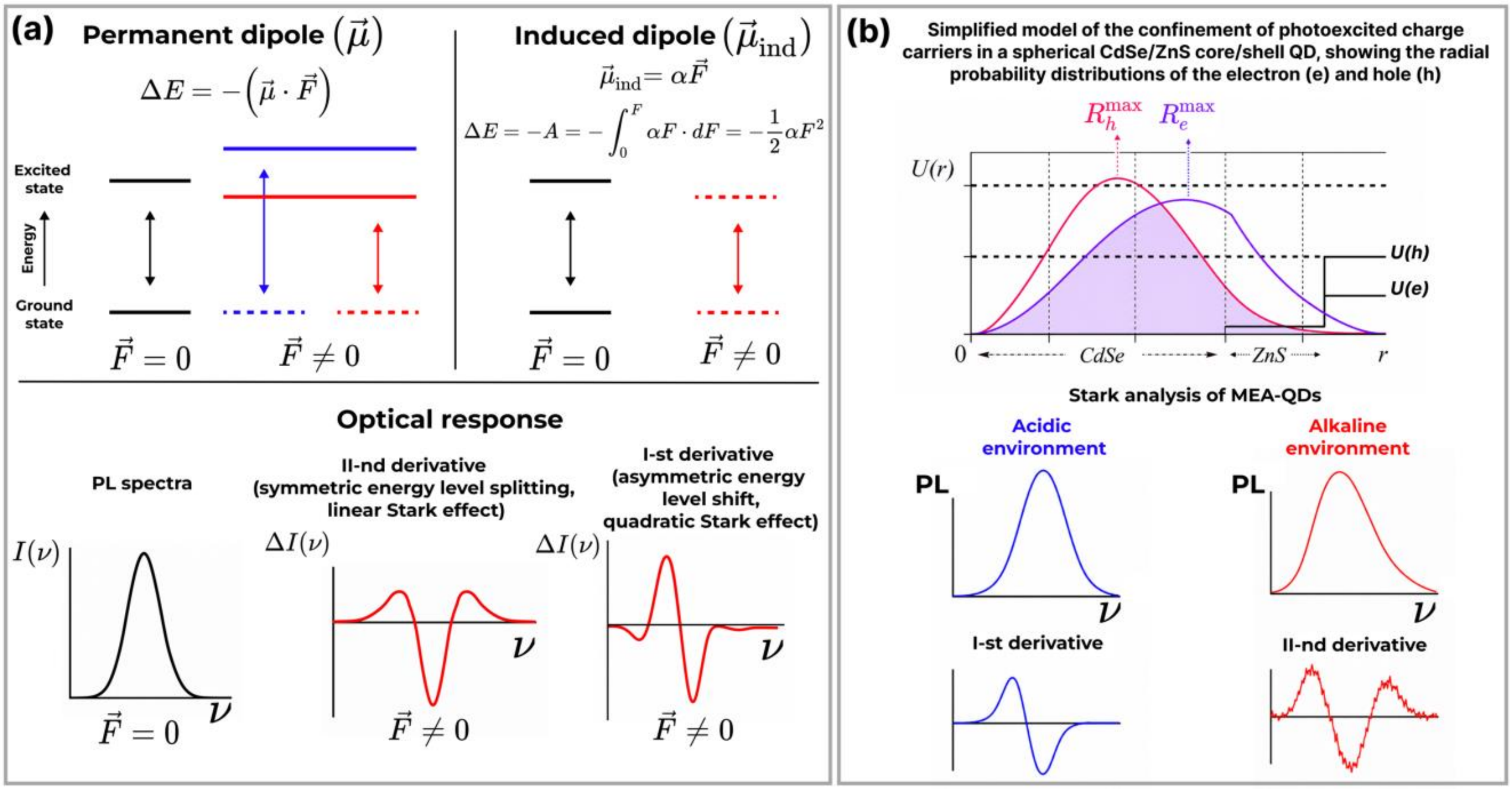

**Figure S1. Physical basis of the quantum-confined Stark effect (QCSE).**
**(a)** Schematic representation of the linear and quadratic Stark effects. **Left:** systems possessing a permanent dipole moment ($\mu \neq 0$) exhibit a linear Stark response, giving rise predominantly to a second-derivative spectral contribution within the framework considered here. **Right:** systems without a permanent dipole moment but with finite polarizability ($\mu = 0$, $\alpha \neq 0$) exhibit a quadratic Stark response, characterized predominantly by a first-derivative spectral contribution.
**(b)** Simplified model of photoexcited charge-carrier confinement in a spherical CdSe/ZnS core/shell QD, showing the radial probability distributions of the electron (e) and hole (h). The electron and hole wavefunctions partially overlap within the nanocrystal (purple), while the maxima of their respective radial probability distributions, $R_e^{max}$ and $R_h^{max}$, are spatially displaced relative to each other.

Changes in the local electrostatic environment can modify the spatial distributions of the electron and hole wavefunctions and thereby alter their overlap, providing a physical basis for the sensitivity of the QD optical response to the local electrostatic environment through the QCSE. Under acidic conditions, the experimentally obtained Stark spectrum is dominated by a first-derivative-like contribution, whereas under alkaline conditions, a second-derivative-like contribution predominates.

To distinguish between different types of field-induced energy-level splitting or shifting from their spectral signatures, Stark spectroscopy commonly employs difference spectra obtained by subtracting the spectrum recorded in the absence of an electric field from that recorded in the presence of the field. These difference spectra are referred to as **Stark spectra**. For symmetric splitting of an energy level, and consequently of the corresponding electronic transition band, the resulting difference spectrum exhibits a symmetric line shape that can be represented predominantly by the **second derivative** of the unperturbed spectrum (Figure S1a, left). Conversely, a field-induced shift of an energy level, resulting in a corresponding shift of the electronic transition band, produces a difference spectrum that can be represented predominantly by the **first derivative** of the unperturbed spectrum (Figure S1a, right). In the simplified limiting cases considered here, these spectral responses correspond to contributions associated with a permanent dipole moment and field-induced polarization, respectively. For an ensemble of chromophores or nanocrystals experiencing heterogeneous local electrostatic environments, the experimentally observed Stark spectrum represents the ensemble-averaged response and can contain a combination of these derivative components.

Figure S1b presents a simplified model of a noninteracting electron and hole confined within a spherically symmetric CdSe/ZnS quantum dot of radius $r_2$ consisting of the CdSe core of radius $r_1$ and the ZnS shell of thickness $r_2 - r_1$. Within this model, the quantum states of the photoexcited electron and hole can be described using the effective-mass approximation for a particle confined in a two-step spherical potential well [2]. The solutions of this problem form a set of eigenfunctions and corresponding energy eigenvalues. The radial probability distributions $R_h = r^2 \cdot \psi_h^2(r)$ and $R_e = r^2 \cdot \psi_e^2(r)$ describe the probability of finding the hole or electron, respectively, at a radial distance $r$ from the center of the QD core.

Because holes have a larger effective mass, the maximum of the hole probability $R_h^{\max}$ distribution is located closer to the center of the core. Electrons, having a smaller effective mass, are characterized by a broader radial distribution whose maximum $R_e^{\max}$ lies closer to the core/shell interface, and the electron wavefunction may extend partially into the shell.

Within this simplified model, the local charge environment at the outer surface of the QD can modify the effective confinement potentials for both the hole, $U_h$, and the electron, $U_e$, by bending, lowering, or raising the corresponding barriers depending on the polarity and charge distribution of the surrounding medium. Under acidic conditions, electrostatic attraction between the electron and nearby protons, H+, or other cationic species in a heterogeneous environment may shift the electron probability distribution toward the QD surface and shell. The maximum of the hole probability distribution may simultaneously shift slightly toward the core center, although this redistribution is expected to be less pronounced because of the larger hole effective mass. As a result, the spatial overlap between the electron and hole eigenfunctions decreases, as illustrated by the purple overlap region in Figure S1b. This reduced electron and hole eigenfunctions overlap is consistent with the experimentally observed decrease in the PL quantum yield of CdSe/ZnS QDs under acidic conditions (Figure 1c).

The opposite trend is expected under alkaline conditions. In this case, the maximum of the electron probability distribution shifts away from the QD surface toward the core, while the maximum of the hole probability distribution may shift slightly toward the core/shell interface. Consequently, the spatial overlap between the electron and hole eigenfunctions increases. The enhanced overlap increases the probability of radiative electron–hole recombination and is consistent with the experimentally observed increase in PL quantum yield under alkaline conditions (Figure 1c).

Variations in the ionic composition and protonation state of biological tissues can modify the local electrostatic environment experienced by QDs and thereby alter their optical properties through the QCSE [3]. In the experimental framework used here, a nonpolar solvent such as toluene serves as an operational **“field-off” reference** because it contains essentially no mobile ions and provides substantially weaker electrostatic interactions than an aqueous ionic environment. Its low dielectric constant (ε ≈ 2.4–2.5 [4]), compared with that of water (ε ≈ 73–80 [5]), further distinguishes this reference environment from aqueous biological media. Biological tissues, by contrast, constitute complex aqueous ionic environments in which the local electrostatic conditions experienced by a QD are influenced by the concentration and spatial distribution of ions, protonation states, charged biomolecules, and local dielectric properties.

Accordingly, tissue-specific variations in the physicochemical microenvironment are expected to produce QCSE-dependent changes in the optical response of QDs, providing a basis for probing electrostatic alterations associated with physiological and pathological states. In the Stark-analysis framework adopted in this work, spectra recorded under nonpolar reference conditions are compared with spectra obtained under aqueous or biological conditions. The latter are operationally designated **“field-on” conditions**, reflecting the presence of local electrostatic interactions capable of perturbing QD electronic states and producing measurable changes in their PL spectra.

Stark analysis is performed by recording QD PL spectra under reference (“field-off”) and electrostatically perturbed (“field-on”) conditions and calculating the corresponding difference spectrum, $\Delta I_{PL}$. In the aqueous calibration experiments, acidic and alkaline buffers provide controlled changes in the local physicochemical environment, whereas in histological tissue sections the QDs experience the considerably more complex electrostatic environment of the biological matrix. In the framework used here, the resulting difference spectrum is referred to as the **Stark spectrum**. Its line shape can be analyzed in terms of the first- and second-derivative components of the reference PL band, thereby providing information on the relative contributions associated with polarizability- and permanent-dipole-dependent Stark responses.

The QCSE therefore enables QDs to function as sensitive probes of their local electrostatic environment, extending their role beyond that of conventional fluorescent labels. First, analysis of the Stark spectral line shape provides insight into the dominant physical contribution to the field-induced optical response, distinguishing predominantly polarizability-dependent from permanent-dipole-dependent behavior. Second, under appropriate calibration conditions, the magnitude of the Stark shift can provide information on the local electric field experienced by the QD [6]. Finally, spatial variations in Stark spectral signatures reflect heterogeneity in the local electrostatic environment surrounding the QDs. Fluorescence imaging combined with Stark spectral analysis can therefore provide spatially resolved maps of relative electrostatic variations within biological tissue sections. Because these electrostatic conditions are influenced by protonation state, ionic composition, charged biomolecules, and local dielectric properties, the resulting QCSE response should be regarded as an **electrostatic fingerprint of the local tissue microenvironment rather than as a direct measurement of pH or absolute electric-field strength**.

# Supplementary Note 2. Optical Properties of As-Synthesized CdSe/ZnS Quantum Dots (TOPO-QDs) and MEA-QDs.

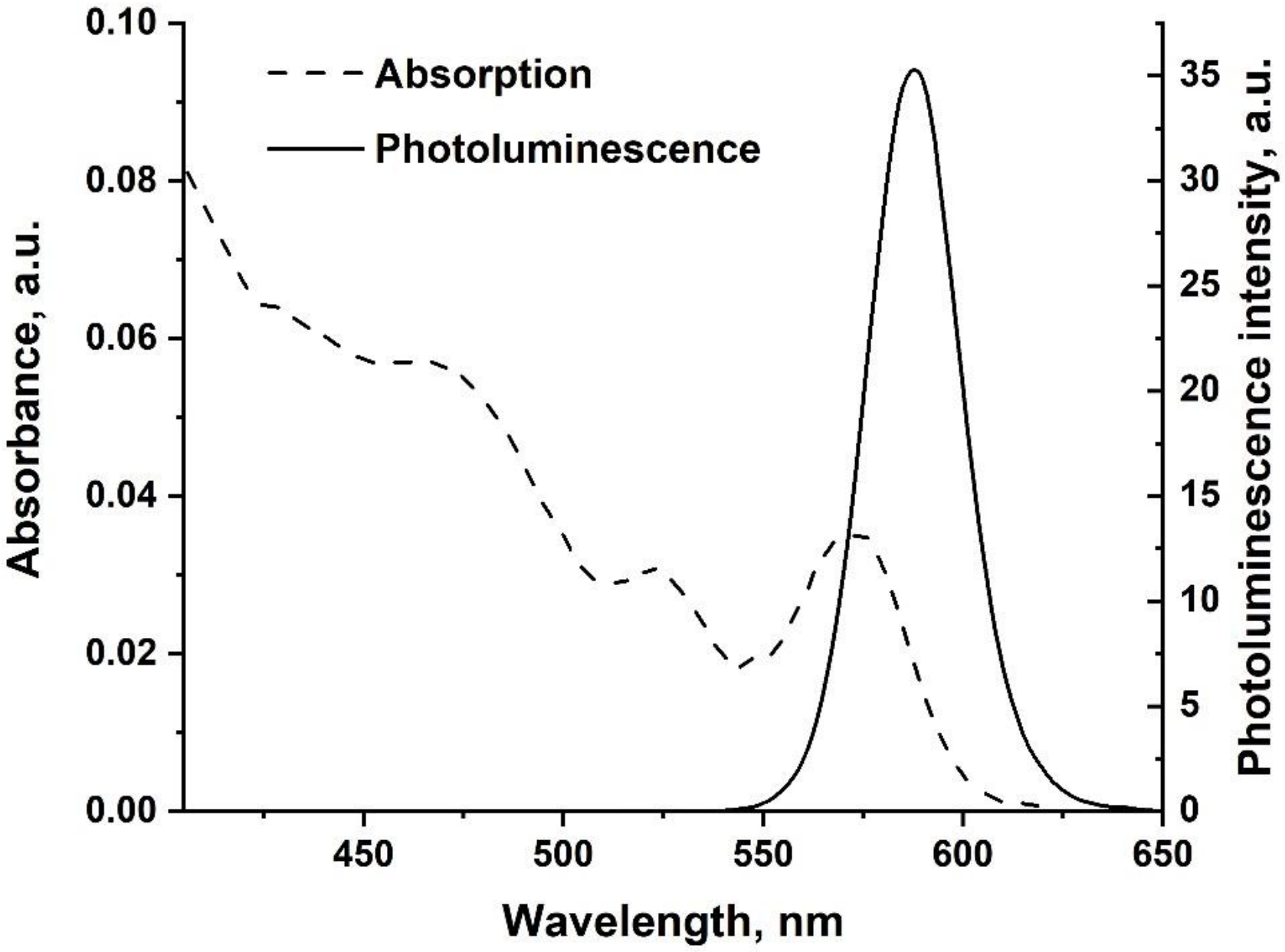

**Figure S2.** Absorption and photoluminescence spectra of the as-synthesized TOPO-capped CdSe/ZnS quantum dots (TOPO-QDs).

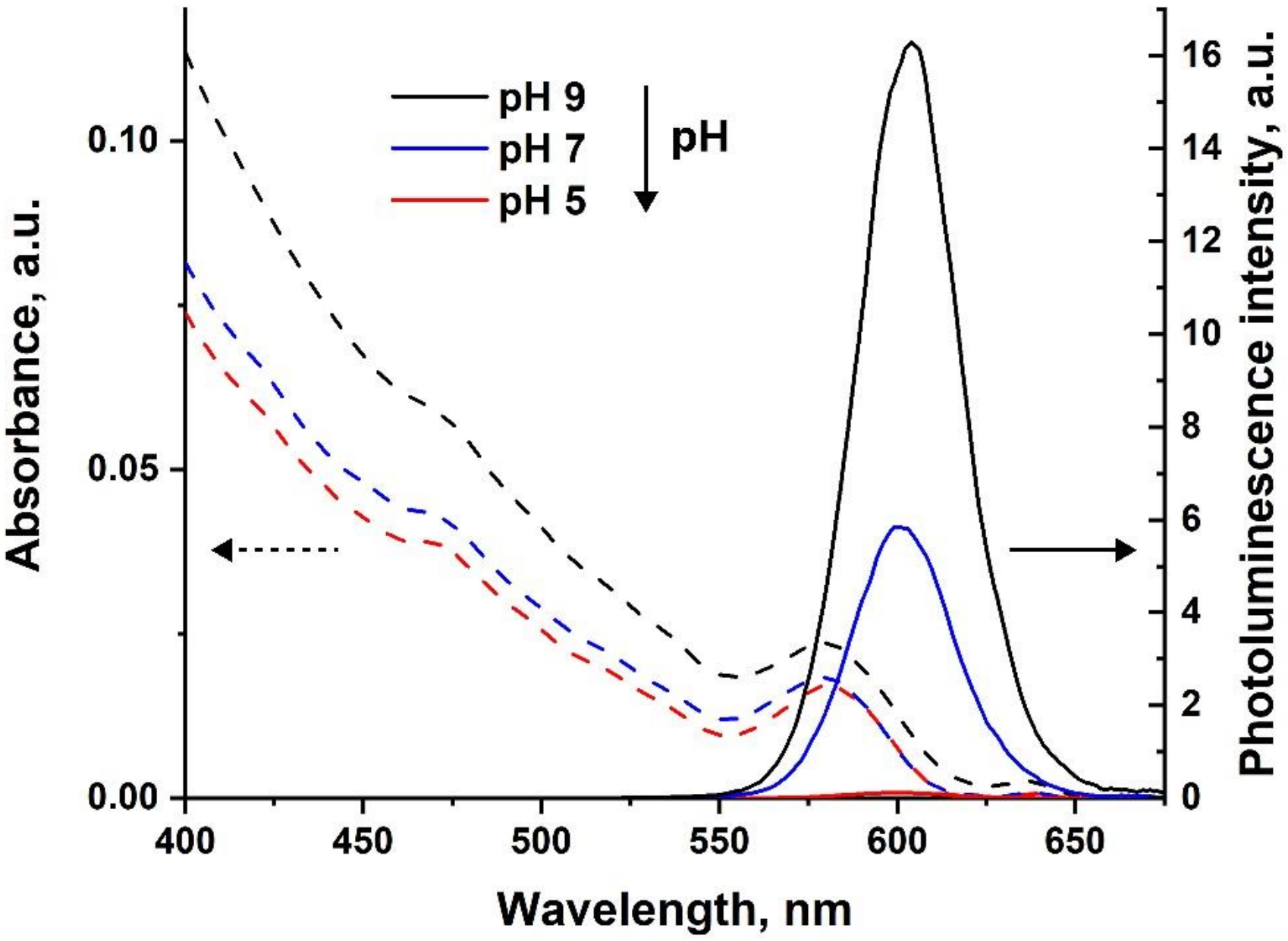

**Figure S3.** Absorption and photoluminescence spectra of MEA-QDs recorded in aqueous solution at different pH.

**Figure S3** shows the photoluminescence (PL) and absorption spectra of MEA-QDs recorded in aqueous solutions at different pH values. As the pH decreased from 9 to 5, the PL intensity of MEA-QDs progressively decreased, accompanied by a slight hypsochromic (blue) shift of the PL band maximum. As shown in Table S1, the mean PL decay time of TOPO-QDs in toluene was substantially longer than that of MEA-QDs in aqueous solutions at both pH 4 and pH 9. The mean PL decay time of TOPO-QDs in toluene, determined by fitting the experimental PL decay curve, was 15.9 ns. For MEA-QDs in aqueous solution at pH 4, the mean PL decay time was 1.3 ns, approximately 12-fold shorter than that of TOPO-QDs in toluene. At pH 9, the mean PL decay time of MEA-QDs was 5.0 ns, approximately 3.2-fold shorter than that of TOPO-QDs in toluene. The concomitant attenuation of the first excitonic absorption feature and quenching of PL under acidic conditions indicate substantial changes in the electronic and excitonic properties of MEA-QDs. Within the electrostatic framework considered here, these observations are consistent with reduced spatial overlap of the electron and hole wavefunctions and with field-induced perturbation of the excitonic state, potentially including partial exciton ionization [7].

## Supplementary Note 3. pH Dependence of the Photoluminescence Intensity and Mean Photoluminescence Decay Time of MEA-QDs: Theoretical Model.

The model assumes that the measured optical response is a weighted contribution of two limiting states of MEA-QDs: a low-emission state dominant under acidic conditions and a high-emission state dominant under alkaline conditions. The fraction of QDs in the high-emission state may be described by a Henderson-Hasselbalch-like term [8]:

$$\mathrm{H}A \leftrightarrow A^- + H^+ \rightarrow pH = pK_a + \log\frac{[A^-]}{[HA]} \rightarrow \alpha_{prot} = \frac{[HA]}{[HA] + [A^-]} = \frac{1}{1 + 10^{pH - pK_a}}$$

where $\alpha_{\text{prot}}$ is a fraction of the protonated form. In our case:

$$I = I_{\min} + \frac{I_{\max} - I_{\min}}{1 + 10^{n \cdot \left(pH_{\frac{1}{2}} - pH\right)}}$$

(**Eq. 5**)

Here, $I_{\min}$ and $I_{\max}$ are the limiting optical responses, $\text{pH}_{1/2}$ is the transition midpoint, and $n$ characterizes the steepness of the transition. This representation does not necessarily imply direct equivalence between $\text{pH}_{1/2}$ and the intrinsic acid dissociation constant ($\text{K}_\text{a}$) $\text{pK}_\text{a}$ of 2-mercaptoethylamine. Rather, $\text{pH}_{1/2}$ reflects an effective pH at which the surface charge state, local electrostatic field, and exciton recombination probability undergo a pronounced change.

## Supplementary Note 4. Analysis of QD Photoluminescence Decay Kinetics.

The experimental PL decay curves $I(t)$ were fitted using a triexponential model:

$$I(t) = \alpha_1 \cdot \exp\left(-\frac{t}{\tau_1}\right) + \alpha_2 \cdot \exp\left(-\frac{t}{\tau_2}\right) + \alpha_3 \cdot \exp\left(-\frac{t}{\tau_3}\right)$$ (**Eq. 6**)

where $I(t)$ is the PL intensity at time $t$, $\alpha_1$, $\alpha_2$ and $\alpha_3$ are the pre-exponential factor (the coefficients of the approximated function at the corresponding exponential factors), $\tau_1$, $\tau_2$ and $\tau_3$ are the decay times corresponding PL decay kinetic components in the system (**Eq. 6**).

The average PL decay time $\bar{\tau}$ was calculated as:

$$\bar{\tau} = \frac{\alpha_1 \cdot \tau_1^2 + \alpha_2 \cdot \tau_2^2 + \alpha_3 \cdot \tau_3^2}{\alpha_1 \cdot \tau_1 + \alpha_2 \cdot \tau_2 + \alpha_3 \cdot \tau_3}$$ (**Eq. 7**)

The fractional contributions ($S_i$) of the individual lifetime components ($\tau_i$) in the PL decay curves (Eq. 6) were calculated as:

$$S_1 = \frac{\alpha_1 \cdot \tau_1}{\alpha_1 \cdot \tau_1 + \alpha_2 \cdot \tau_2 + \alpha_3 \cdot \tau_3}$$

$$S_2 = \frac{\alpha_2 \cdot \tau_2}{\alpha_1 \cdot \tau_1 + \alpha_2 \cdot \tau_2 + \alpha_3 \cdot \tau_3}$$ **(Eq. 8)**

$$S_3 = \frac{\alpha_3 \cdot \tau_3}{\alpha_1 \cdot \tau_1 + \alpha_2 \cdot \tau_2 + \alpha_3 \cdot \tau_3}$$

where $S_1 + S_2 + S_3 = 1$.

The absolute error in the mean PL decay time, accounting for both the fitting error of the mean PL decay curve and the instrumental error, was typically 0.04 – 0.05 ns, indicating high precision in the PL lifetime measurements.

**Table S1.** PL decay parameters of decays for TOPO-QDs in toluene solution, MEA-QDs in aqueous solutions at pH 4 and 9 and PL decay parameters measured in colonic glands ($H_{gl}$) and stroma ($H_{str}$) from histologically normal mucosa, as well as in tumor glands ($T_{gl}$) and tumor stroma ($T_{str}$) recorded at the PL band maximum, T = 293 K. Excitation laser wavelength was 407 nm.

| | $\alpha_1$ | $\tau_1$, ns | $S_1$, % | $\alpha_2$ | $\tau_2$, ns | $S_2$, % | $\alpha_3$ | $\tau_3$, ns | $S_3$, % | $\bar{\tau}$, ns |
|---|---|---|---|---|---|---|---|---|---|---|
| Toluene | 0.306 | 1.29 | 3.7 | 0.373 | 9.87 | 34.8 | 0.320 | 20.28 | 61.4 | 15.94 |
| pH 4 | 0.919 | 0.08 | 41.9 | 0.071 | 0.92 | 35.7 | 0.010 | 4.12 | 22.4 | 1.29 |
| pH 9 | 0.645 | 0.30 | 13.7 | 0.306 | 2.38 | 50.7 | 0.049 | 10.40 | 35.7 | 4.95 |
| $H_{gl}$[*] | 216.34 | 2.053 | 48.39 | 3.95 | 3.951 | 1.70 | 62.29 | 7.353 | 49.91 | 4.73 |
| $H_{str}$[**] | 96.65 | 1.271 | 24.72 | 51.23 | 5.259 | 54.22 | 4.36 | 24.007 | 21.06 | 8.22 |
| $T_{gl}$[***] | 57.83 | 1.204 | 7.87 | 75.91 | 4.601 | 39.49 | 21.21 | 21.95 | 52.64 | 13.47 |
| $T_{str}$[****] | 147.82 | 2.096 | 18.98 | 6.781 | 24.79 | 33.67 | 24.79 | 31.192 | 47.36 | 17.45 |

[*]$H_{gl}$ – normal gland; [**]$H_{str}$ – normal stroma [***]$T_{gl}$ – Tumor glands; [****]$T_{str}$ – Tumor stroma

## Supplementary Note 5. Statistical Analysis and Error Estimation of Spectroscopic Data.

For each experimental group, statistical analysis was performed using 16 replicate spectral measurements for histologically normal tissue and 9 replicate spectral measurements for tumor tissue. The mean PL peak wavelength ($\bar{\lambda}$) and the corresponding sample standard deviation were calculated from the individual measurements. The standard error of the mean (SEM) was calculated as the sample standard deviation divided by the square root of the number of measurements. Confidence intervals were determined using Student's t-distribution. A 95% confidence level was used throughout the analysis.

The absolute error of the PL peak wavelength ($\bar{\lambda}$) was calculated as:

$$\Delta\bar{\lambda} = \sqrt{(\Delta\lambda_{instr})^2 + (\Delta\lambda_r)^2 + (\Delta\lambda_{SEM})^2} \qquad (\textbf{Eq. 9})$$

where $\Delta\lambda_{instr}$ is the instrumental error (0.005 nm), $\Delta\lambda_r$ is the rounding error (0.005 nm) and $\Delta\lambda_{SEM}$ is the standard error associated with the 95% confidence interval of the mean PL peak wavelength.

The SEM error ($\Delta\lambda_{SEM}$) was calculated as:

$$\Delta\lambda_{SEM} = t_{n,P} \cdot \sqrt{\frac{\sum_{i=1}^{n}\left(\lambda_i - \bar{\lambda}\right)^2}{N \cdot (N - 1)}} \qquad (\textbf{Eq. 10})$$

where $N$ is the number of replicate spectral measurements, $\lambda_i$ is the PL peak wavelength obtained in the $i$-th measurement, $\bar{\lambda}$ is the mean PL peak wavelength, and $t_{n,P}$ is the critical value of Student’s t-distribution for a 95% confidence interval. The corresponding critical values were 2.131 for $N = 16$ and 2.306 for $N = 9$.

Relative measurement error ($\varepsilon$) of the PL peak wavelength ($\bar{\lambda}$) was calculated as:

$$\varepsilon = \frac{\Delta\bar{\lambda}}{\bar{\lambda}} \qquad (\textbf{Eq. 11})$$

The errors in the full width at half maximum (FWHM) was estimated using the same procedure as described above. The relative errors in the PL peak wavelength and the FWHM were less than 0.2% and 1%, respectively, demonstrating high precision in the PL spectral measurements.

Table S2 summarizes the statistical analysis and uncertainty estimates for the spectroscopic measurements.

**Table S2. Statistical analysis of the photoluminescence (PL) spectral parameters of MEA-QDs in normal and carcinoma glandular regions.**

| | Normal colonic glands | | Carcinoma glands | |
|---|---|---|---|---|
| № | PL peak maximum, nm | FWHM* of PL spectra, nm | PL peak maximum, nm | FWHM* of PL spectra, nm |
| 1 | 585.2624 | 37.29210 | 579.86291 | 38.71499 |
| 2 | 585.8172 | 38.06091 | 581.28506 | 39.14232 |
| 3 | 585.3611 | 36.63352 | 578.56922 | 38.61239 |
| 4 | 585.0034 | 38.04784 | 580.32263 | 39.95904 |
| 5 | 585.1299 | 37.14519 | 581.68573 | 39.60981 |
| 6 | 585.5678 | 37.38447 | 580.94259 | 39.42173 |
| 7 | 584,9188 | 37.50537 | 582.57783 | 39.19606 |
| 8 | 585.6919 | 38.28942 | 582.75253 | 39.45433 |
| 9 | 585.2402 | 38.15884 | 581.47186 | 38.91775 |
| 10 | 584.9484 | 36.55890 | | |
| 11 | 586.9639 | 37.67206 | | |
| 12 | 585.9855 | 37.61300 | | |
| 13 | 585.1414 | 36.53889 | | |
| 14 | 586.1066 | 38.21487 | | |
| 15 | 586.7518 | 38.51218 | | |
| 16 | 586.4559 | 37.99508 | | |
| | | | | |
| **Mean ± 95%** | **585.65 ± 0.35** | **37.60 ± 0.34** | **581.05 ± 1.02** | **39.23 ± 0.33** |

* FWHM, full width at half maximum of PL spectrum.

***For normal colonic mucosa glands:*** PL wavelength maximum ($\lambda$) is 585.65 ± 0.35 nm ($\varepsilon$ = 0.0598 %) and FWHM of PL spectra is 37.60 ± 0.34 nm ($\varepsilon$ = 0.9043 %).

***For carcinoma glands:*** PL wavelength maximum ($\lambda$) is 581.05 ± 1.02 nm ($\varepsilon$ = 0.1755 %) and FWHM of PL spectra is 39.23 ± 0.33 nm ($\varepsilon$ = 0.8412 %).

Additionally, the statistical significance of these differences was evaluated using Welch’s t-test [9]. Statistically significant differences between normal colonic mucosa and carcinoma glands were observed for both the PL peak position ($p = 1.64 \cdot 10^{-6} \ll 0.001$) and FWHM ($p = 1.59 \cdot 10^{-7} \ll 0.001$). Carcinoma glands exhibited a hypsochromic shift of the PL maximum by approximately 4.59 nm, accompanied by an increase in the spectral FWHM of approximately 1.62 nm (**Table S3**).

**Table S3 Statistical comparison of the photoluminescence (PL) spectral parameters of MEA-QDs in normal colonic mucosa and carcinoma glands using Welch’s t-test.**

| | PL peak maximum, nm | t | degrees of freedom (df) | p-value | Full width at half maximum of PL spectra, nm | t | df | p-value |
|---|---|---|---|---|---|---|---|---|
| Normal colonic glands | 585.647 ± 0.649 * | 9.786 | 10.219 | $1.64 \cdot 10^{-6}$ | 37.601 ± 0.636 * | -7.543 | 21.909 | $1.59 \cdot 10^{-7}$ |
| Carcinoma glands | 581.052 ± 1.322 * | | | | 39.225 ± 0.435 * | | | |

*Values are presented as mean ± standard deviation (SD, $N = 16$ for normal colonic glands and $N = 9$ for carcinoma glands). Statistical differences between normal colonic mucosa and carcinoma glands were evaluated using a two-sided Welch’s t-test.

## Supplementary Note 6. Fluorescence Imaging and Reproducibility Across Independent Colorectal Tissue Specimens.

Figure S6 shows representative PL images of MEA-QD-stained human colorectal tissue specimens from independent individuals representing four tissue categories: histologically normal colonic mucosa (a), low-grade rectal adenocarcinoma (b), adenoma (c), and high-grade adenocarcinoma (d). The specimens shown in panels (a) and (b) were stained with yellow-emitting MEA-QDs with a PL band maximum at approximately 580 nm (Figure S3), whereas those shown in panels (c) and (d) were stained with red-emitting MEA-QDs with a PL band maximum at approximately 620 nm.

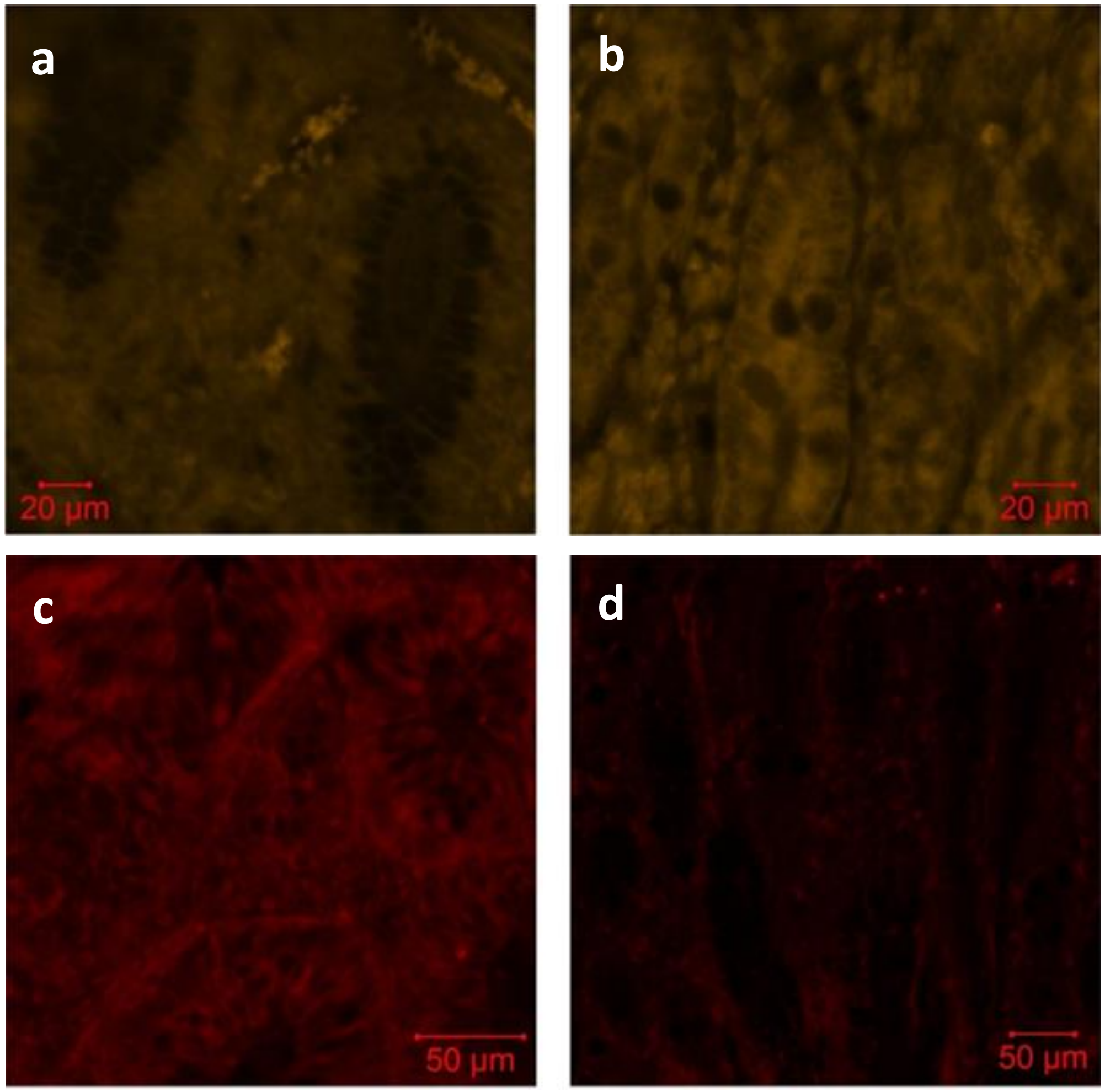

**Figure S6. Representative PL images of MEA-QD-stained human colorectal tissue specimens from four independent individuals representing different tissue categories.**
**(a)** Histologically normal colonic mucosa, **(b)** low-grade rectal adenocarcinoma, **(c)** adenoma, and **(d)** high-grade adenocarcinoma.

Specimens shown in **(a)** and **(b)** were stained with yellow-emitting MEA-QDs with a PL band maximum at approximately 580 nm (Figure S3), whereas specimens shown in **(c)** and **(d)** were stained with red-emitting MEA-QDs with a PL band maximum at approximately 620 nm.

All tissue specimens included in the study were analyzed by FLIM and hyperspectral confocal PL microscopy, and the mean PL decay times and Stark spectra of MEA-QDs were determined. Stark spectra obtained separately from the stromal and glandular compartments were analyzed by comparison with the first and second derivatives of the reference PL spectrum of TOPO-QDs recorded in toluene. Within each pathological category, the principal Stark spectral features and the corresponding quantitative parameters were reproducible across the independent specimens, within the experimental variability determined as described in Supplementary Note 5.

Importantly, yellow-emitting MEA-QDs (PL maximum at approximately 580 nm) and red-emitting MEA-QDs (PL maximum at approximately 620 nm) exhibited similar Stark spectral line shapes within the same pathological categories. The magnitude of the spectral shifts was greater for the red-emitting QDs, reaching a maximum of approximately 16 nm compared with approximately 9 nm for the yellow-emitting QDs. This difference is consistent with the size dependence of the QCSE in semiconductor QDs, for which the magnitude of the field-induced spectral response depends on the strength of quantum confinement. Despite the difference in the absolute magnitude of the spectral shifts, yellow- and red-emitting MEA-QDs exhibited similar trends in pathology-associated changes in the spectral parameters (Figure 9).

## Supplementary References

(1) Bethe, H. A.; Salpeter, E. E. Quantum Mechanics of One- and Two-Electron Atoms; Springer Berlin Heidelberg: Berlin, Heidelberg, **1957**. https://doi.org/10.1007/978-3-662-12869-5.

(2) Dabbousi, B. O.; Rodriguez-Viejo, J.; Mikulec, F. V.; Heine, J. R.; Mattoussi, H.; Ober, R.; Jensen, K. F.; Bawendi, M. G. (CdSe)ZnS Core−Shell Quantum Dots: Synthesis and Characterization of a Size Series of Highly Luminescent Nanocrystallites. *J. Phys. Chem. B* **1997**, *101* (46), 9463–9475. https://doi.org/10.1021/jp971091y.

(3) Li, J.; Wang, D.; Zhang, G.; Yang, C.; Guo, W.; Han, X.; Bai, X.; Chen, R.; Qin, C.; Hu, J.; Xiao, L.; Jia, S. The Role of Surface Charges in the Blinking Mechanisms and Quantum-Confined Stark Effect of Single Colloidal Quantum Dots. *Nano Res.* **2022**, *15* (8), 7655–7661. https://doi.org/10.1007/s12274-022-4389-0.

(4) Ramana, Ch. V. V.; Kumar, A. B. V. K.; Kumar, A. S.; Kumar, M. A.; Moodley, M. K. Dielectric and Excess Dielectric Constants in Non Polar+polar Binary Liquid Mixtures of Toluene with Alcohols at 303, 313 and 323K. *Thermochim. Acta* **2013**, *566*, 130–136. https://doi.org/10.1016/j.tca.2013.05.022.

(5) Mayrovitz, H. N. Assessing Free and Bound Water in Skin at 300 MHz Using Tissue Dielectric Constant Measurements with MoistureMeterD. In Lymphedema; Greene, A. K., Slavin, S. A., Brorson, H., Eds.; Springer International Publishing: Cham, **2015**, 133–148. https://doi.org/10.1007/978-3-319-14493-1_13.

(6) Pokutnyi, S. I.; Naumenko. O. V. Size Quantization Stark Effect in Quantum Dots. *Optics* **2014**, *3* (6-1), 57-60. https://doi.org/10.11648/j.optics.s.2014030601.19.

(7) Joe, A. Y.; Mier Valdivia, A. M.; Jauregui, L. A.; Pistunova, K.; Ding, D.; Zhou, Y.; Scuri, G.; De Greve, K.; Sushko, A.; Kim, B.; Taniguchi, T.; Watanabe, K.; Hone, J. C.; Lukin, M. D.; Park, H.; Kim, P. Controlled Interlayer Exciton Ionization in an Electrostatic Trap in Atomically Thin Heterostructures. *Nat. Commun.* **2024**, *15*, 6743. https://doi.org/10.1038/s41467-024-51128-9.

(8) Po, H. N.; Senozan, N. M. The Henderson-Hasselbalch Equation: Its History and Limitations. *J. Chem. Educ.* **2001**, *78* (11), 1499. https://doi.org/10.1021/ed078p1499.

(9) Derrick, B.; Toher, D.; White, P. Why Welch’s Test Is Type I Error Robust. *Quant. Methods Psychol.* **2016**, *12* (1), 30–38. https://doi.org/10.20982/tqmp.12.1.p030.